# CellGemma-E4B degrades its baseline input on cross-cell drug responses

**Michele Ronco**[1,2,*]

[1]Joint Research Centre, Ispra, Italy  [2]ALLKURE, Rome, Italy

**Abstract**

Perturbation foundation models aim to predict how individual cellular states respond to targeted drugs, yet standard evaluation metrics such as Pearson $\Delta$ conflate average drug effects across cell lines with cell-specific responses. Here we audit Google DeepMind's 4.5-billion-parameter CellGemma-E4B on external single-cell transcriptional (MIX-Seq) and drug-sensitivity (PRISM) benchmarks against matched baselines. Although CellGemma-E4B ranks drugs globally by average MAPK suppression, on drug-mean-subtracted cross-cell residual correlation its generated outputs degrade the model's own unperturbed baseline input 8.9× across 14 experiments, capture under 10% of the biological replicate ceiling zero-shot, and fall below chance on four of five PRISM sensitivity contrasts. Probing frozen internal representations reveals intact cellular biology that collapses 2.7× at the generation boundary once perturbation conditioning is introduced, driven by active-only fine-tuning curation, Pearson $\Delta$ shrinkage and the decoder's zero-expression floor clipping. Bypassing autoregressive generation with a regularized linear readout restores cross-cell recovery 8.5× under matched cross-validation and rescues blind drug repurposing in resistant tumor models, although unperturbed baseline expression and classical models remain the stronger benchmark.

## Introduction

Building virtual cells capable of predicting how individual cellular states respond to chemical and genetic interventions is a central goal of computational biology[1]. Early perturbation models tackled this challenge through specialized inductive biases—including latent-space arithmetic, neural optimal transport and gene-regulatory graphs—designed to separate basal cell identity from treatment effects[2–6]. Because task-specific architectures often struggled to generalize across unseen cellular contexts, the field pivoted toward single-cell foundation models pretrained on millions of unperturbed transcriptomes, such as Geneformer, scGPT and scFoundation, on the premise that broad self-supervised pretraining would capture transferable gene regulation[7–9]. Most recently, perturbation-scale foundation models have combined billion-parameter backbones with massive perturbation corpora spanning tens to hundreds of millions of profiles[10–14], culminating in Google DeepMind's 4.5-billion-parameter CellGemma-E4B[15]. Pretrained on 564 million single-cell profiles and fine-tuned across ten perturbation datasets, CellGemma-E4B reported a 1.00 pairwise win rate on Pearson $\Delta$ Normalized Recovery (49% of empirical replicate agreement overall and 0.76 on Tahoe-100M), raising the question of whether scale has solved context-specific drug response prediction.

These scaling milestones have coincided with an active debate over how perturbation models should be evaluated. Independent benchmarks across genetic and chemical screens repeatedly find that deep-learning architectures and fine-tuned foundation models fail to outperform simple mean, principal-component or linear baselines[16–22]. High aggregate correlations often reflect systematic control-versus-perturbation shifts or Simpson's paradox, motivating mean-subtracted and variation-controlled frameworks such as Systema[23], DrEval[24] and the Virtual Cell Challenge[25,26]. Conversely, other studies argue that poorly calibrated metrics can reward uninformative baselines and obscure real predictive gains[27,28]. Recent audits of Tahoe-100M[29] further complicate interpretation: split-half ceilings share well-level variance[30], whereas cross-plate residual reliability is severely attenuated[31], making it difficult to separate true model failure from assay noise.

*Correspondence: info@allkure.org

Chemical perturbation benchmarks also conflate two distinct biological tasks. Average drug ranking asks how one compound differs from another across cancer cells overall. Cross-cell specificity asks how two tumors differ under the same compound—separating sensitive from resistant genotypes or identifying rescue therapies after acquired resistance and drug-tolerant persister reprogramming[32–34].

Here we evaluate whether CellGemma-E4B predicts cell-specific drug responses and identify why its generated outputs fail. We establish a reproducible external benchmark outside Tahoe-100M by pairing native single-cell drug perturbation profiles from MIX-Seq[35] with drug-sensitivity viability measurements from Broad PRISM[36] and matched baselines, including unperturbed baseline expression and the random-forest baseline of McFarland et al.[35]. Rather than treating CellGemma-E4B as a black box, we probe its frozen internal hidden states across the prompt and generation boundary to locate where cross-cell biological signal is lost, and use pre-registered ablations and controlled interventions to isolate the training and decoding mechanisms responsible. Finally, we show that bypassing autoregressive generation with a regularized linear readout on frozen internal states restores cross-cell prediction and rescues blind drug repurposing in resistant tumor cell models, while unperturbed baseline expression and classical models still set the benchmark bar for precision oncology.

## Results

### Pre-specified external benchmark and cross-experiment replicate ceiling

To separate model behavior from the noise floor of Tahoe-100M cross-plate replicates (all-gene $r = 0.133$), we pre-specified a model-free external benchmark before running inference. Screening all 13 small-molecule oncology drugs in MIX-Seq native 10x single-cell RNA-seq[35] admitted 12 compounds with verified canonical SMILES (excluding BRD-3379), yielding 766 drug–cell pairs across 14 experiments and 169 cancer cell lines spanning ten mechanisms. Six compounds overlap both Tahoe-100M and LINCS L1000[37], five appear only in L1000 (including JQ1 from SciPlex 3[38]), and the macrocyclic MCL1 inhibitor AZD5991 is strictly out of distribution. Raw pseudobulk counts were normalized directly to CellGemma's published library depths[15].

Cross-experiment reproducibility in MIX-Seq is high without split-half inflation. Across three independent trametinib experiments, cell-line bootstrapping yielded an all-gene cross-cell residual ceiling of 0.546 and a top-200 drug-responsive gene ceiling of 0.701 (Extended Data Fig. 2), remaining essentially unchanged when the smallest replicate pair was excluded. MIX-Seq therefore provides a biological signal fourfold to sevenfold cleaner than Tahoe-100M cross-plate replicates.

Following mean-subtracted perturbation standards[17,19,24], we pre-specified cross-cell residual correlation as the primary endpoint, under which any cell-agnostic drug mean scores identically zero. As an orthogonal drug-sensitivity benchmark, we screened six DepMap genotype–drug contrasts against Broad PRISM viability measurements[36] (Table 2). Five contrasts cleared pre-specified sensitivity and statistical-power criteria (*EGFR* kinase domain with osimertinib, *TP53* wild-type with idasanutlin, *BRAF* V600 with dabrafenib, *PIK3CA* hotspot with alpelisib and *ERBB2* amplified with tucatinib; mean PRISM AUROC 0.851), whereas *ERBB2* missense with tucatinib sat at chance (AUROC 0.497) and was quarantined before inference as a negative control.

## CellGemma-E4B degrades its own baseline input at the generation boundary

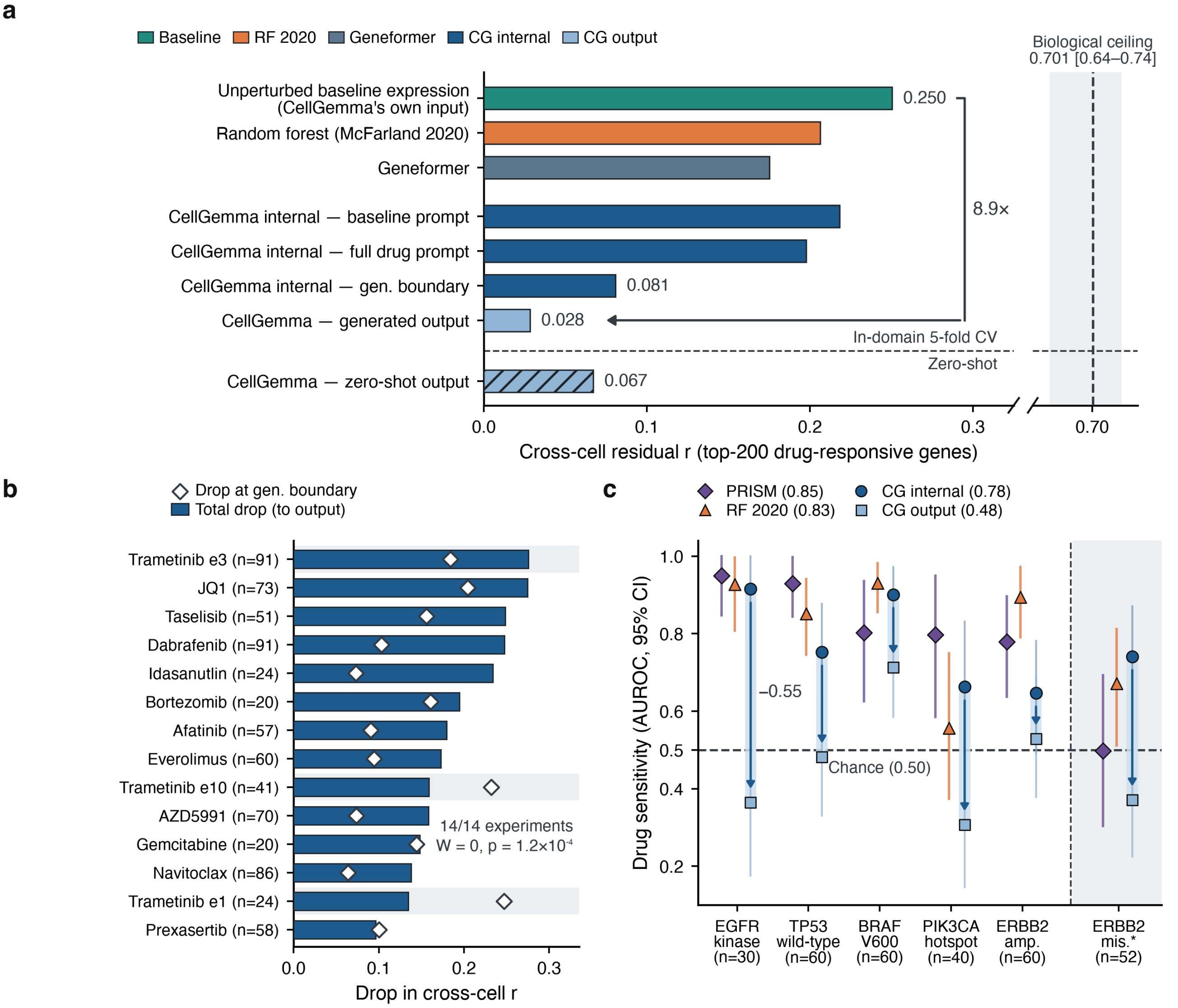

**Fig. 1 | CellGemma-E4B degrades its baseline input 8.9× at the generation boundary. a**, Cross-cell residual correlation hierarchy on MIX-Seq (14 experiments, 766 native 10x pairs, top-200 drug-responsive genes): all in-domain arms use five-fold CV cosine 5-NN except the random forest of McFarland et al.[35], separated by the dashed line from zero-shot inference and the biological replicate ceiling at 0.701 (95% CI [0.641, 0.740]). **b**, Per-experiment collapse across all 14 MIX-Seq runs ($n$ in parentheses; gray bands mark trametinib ceiling replicates): dark-blue bars show total drop ($\Delta r = \text{baseline internal} - \text{generated output}$, positive on 14/14 runs, Wilcoxon $W = 0$, $p = 1.22 \times 10^{-4}$), and white diamonds mark the position-matched drop already incurred at `<|turn>model` (14/14 positive, $W = 0$, $p = 1.22 \times 10^{-4}$). **c**, Broad PRISM viability AUROC across six genotype–drug contrasts (2,000-resample 95% CIs; means across the five admitted contrasts in legend; *ERBB2* missense negative control shaded on right; full ROC curves in Extended Data Fig. 6).

Across all 766 native MIX-Seq pairs using the official Tahoe-100M decoder and global-prior prompt, CellGemma-E4B ranked compounds well globally while failing at cross-cell specificity (Fig. 1a,b and Table 1). On the largest multi-drug MIX-Seq experiment, average predicted MAPK suppression correlated strongly with observed drug averages (Spearman $\rho = +0.786$), ranking trametinib first in every shared cell line. On conventional Pearson $\Delta$ across all 14 experiments, however, a cell-agnostic leave-one-out drug mean already reached 0.755 compared with 0.124 for CellGemma-E4B zero-shot, confirming that Pearson $\Delta$ primarily rewards average drug effects shared across cell lines.

Evaluating every representation along CellGemma-E4B's pipeline under identical five-fold cross-validation revealed a monotonic degradation of the model's own starting input (Fig. 1a and Table 1). Unperturbed baseline expression scored +0.250 with cosine nearest-neighbor decoding (+0.304 with L2 Ridge), outperforming every downstream model. Both the random-forest baseline of McFarland et al.[35] trained on unperturbed expression (+0.206; outperforming CellGemma outputs on 12 of 14 runs, $p = 6.10 \times 10^{-4}$) and frozen Geneformer (+0.175) sat well above CellGemma's generated outputs. Matching dimensionality strictly through fold-internal PCA or varying baseline gene selection preserved the identical hierarchy (Table 1).

Probing CellGemma-E4B's frozen penultimate hidden states pinpointed where cellular state is lost (Fig. 1a,b). On baseline-only prompts containing zero drug tokens, the final `<|turn>model` token preserved cross-cell biology (+0.218), and sequence-averaged prompt hidden states remained largely intact even after full drug conditioning (+0.198). At the position-matched `<|turn>model` generation-boundary token under full perturbation conditioning, however, performance plunged 2.7× to +0.081, dropping on all 14 of 14 experiments ($p = 1.22 \times 10^{-4}$; Fig. 1b). Because both prompts terminate with identical control tokens and share identical 2,560-dimensional geometry, this cliff cannot reflect token pooling or dimensionality. Autoregressive decoding degraded performance further to +0.028 across every readout tested—an 8.9× degradation of CellGemma's own baseline input (14 of 14 runs worse, $p = 1.22 \times 10^{-4}$; Table 1).

Separating evaluation regimes confirmed the same ceiling under zero-shot transfer (Fig. 1a and Table 1). Evaluated zero-shot with no MIX-Seq labels, CellGemma-E4B scored +0.067, capturing 9.6% of the 0.701 replicate ceiling, with six experiments near zero and partial signal restricted to bortezomib, trametinib and idasanutlin. A cell-line-disjoint zero-shot transfer baseline from Tahoe-100M to MIX-Seq similarly dropped to +0.062 across shared runs, indicating that Tahoe-100M's small, noisy training distribution limits zero-shot transfer even before generation collapses outputs further.

Orthogonal Broad PRISM viability contrasts independently confirmed both intact internal representations and generative collapse (Fig. 1c, Table 2 and Extended Data Fig. 6). Zero-shot generated outputs averaged 0.479 AUROC across the five admitted contrasts and failed on four of five, succeeding only on *BRAF* V600 while falling below chance on *EGFR* kinase domain and *PIK3CA* hotspot; supervised probes trained on generated outputs did not rescue them (Table 1). By contrast, probing CellGemma's frozen baseline internal state on prompts containing no genotype text succeeded on all five contrasts with a mean AUROC of 0.776, surpassing Geneformer and raw baseline PCA. Even so, the random-forest baseline of McFarland et al.[35] reached 0.832 mean AUROC, outperforming every foundation model on identical inputs (Fig. 1c and Table 2).

Two controls define the scope of the PRISM findings. On the quarantined *ERBB2* missense negative control, supervised baseline probes detected the mutation's baseline transcriptional signature while PRISM confirmed that this mutation does not confer tucatinib sensitivity (Table 2). Moreover, because PRISM prompts include explicit genotype text inside cell-line metadata, baseline and full-prompt `<|turn>model` states differed only modestly, whereas unmatched sequence mean-pooling inflated AUROC by averaging over genotype text tokens (Table 1). The pre-generation boundary cliff is therefore specifically demonstrated on label-free single-cell MIX-Seq, while PRISM confirms that genotype discrimination preserved inside penultimate hidden states disappears during autoregressive generation.

**Table 1 |** Cross-cell specificity across strictly separated evaluation regimes (MIX-Seq and Broad PRISM).

| Regime | Representation / Method | MIX-Seq 5-NN ($r$) | MIX-Seq Ridge ($r$) | PRISM AUROC | Control / Summary |
| --- | --- | ---: | ---: | ---: | --- |
| 5-fold CV | Unperturbed baseline (all genes) | +0.250 | +0.304 | 0.712 | Fold 1k +0.265; exp 1k +0.226; PCA-20 +0.256 |
| 5-fold CV | Random forest (McFarland et al.[35]) | +0.206 | — | 0.832 | 12/14 vs. CG output ($p = 6.10 \times 10^{-4}$) |
| 5-fold CV | CellGemma internal — baseline | +0.218 | +0.239 | 0.776 | Token-mean +0.215; PCA-20 +0.208; Pearson Δ 0.784 |
| 5-fold CV | CellGemma internal — full prompt (mean) | +0.198 | +0.221 | 0.948 | PRISM includes genotype text; baseline end 0.752 |
| 5-fold CV | CellGemma internal — linear loss heads | — | +0.224 / +0.226 | — | Pearson-Δ (+0.224); Residual-Cosine (+0.226) |
| 5-fold CV | Geneformer (frozen penultimate, std.) | +0.175 | +0.230 | 0.742 | Matched PCA-20 +0.176 |
| 5-fold CV | CellGemma — gen. boundary (<|turn>model) | +0.081 | +0.085 | 0.727 | 2.7× cliff (14/14, $p = 1.22 \times 10^{-4}$); final layer +0.080 |
| 5-fold CV | CellGemma — generated output | +0.028 | +0.044 | 0.558–0.640 | 8.9× drop vs. baseline (14/14, $p = 1.22 \times 10^{-4}$) |
| Zero-shot | CellGemma — zero-shot output | +0.067 | — | 0.479 | 9.6% of ceiling; 4/5 PRISM failed |
| Zero-shot | Tahoe-100M → MIX-Seq (cell-disjoint) | +0.062 | — | — | 7 shared runs; 0.133 Tahoe reliability |
| Reference | Replicate ceiling / PRISM viability | 0.701 | — | 0.851 | All-gene 0.546; LOO drug mean Pearson Δ 0.755 |

**Table 2 |** Per-contrast Broad PRISM AUROCs and zero-RNA floor within-cell downregulated versus upregulated inversion.

| Contrast (Drug, $n$) | PRISM | RF 2020 | CG Internal | CG Output | Within-Cell $r$ (−G / +G) | Floor → Inv. |
| --- | ---: | ---: | ---: | ---: | ---: | ---: |
| *EGFR* kinase (osimertinib, 30) | 0.950 | 0.927 | 0.915 | 0.365 | −0.801 / +0.092 | 0.470 → 0.510 |
| *TP53* wild-type (idasanutlin, 60) | 0.929 | 0.851 | 0.752 | 0.482 | −0.803 / +0.228 | 0.249 → 0.299 |
| *BRAF* V600 (dabrafenib, 60) | 0.803 | 0.931 | 0.901 | 0.713 | −0.818 / +0.118 | 0.729 → 0.684 |
| *PIK3CA* hotspot (alpelisib, 40) | 0.797 | 0.556 | 0.663 | 0.308 | −0.752 / +0.035 | 0.572 → 0.628 |
| *ERBB2* amp. (tucatinib, 60) | 0.779 | 0.894 | 0.647 | 0.529 | −0.835 / +0.224 | 0.536 → 0.563 |
| Mean (5 admitted contrasts) | 0.851 | 0.832 | 0.776 | 0.479 | −0.835 to −0.752 / +0.035 to +0.228 | — |
| *ERBB2* missense, neg. ctrl (52) | 0.497 | 0.670 | 0.740 | 0.371 | −0.794 / +0.200 | 0.320 → 0.453 |

## Within-model ablations rule out the decoder, global prior and genotype labels

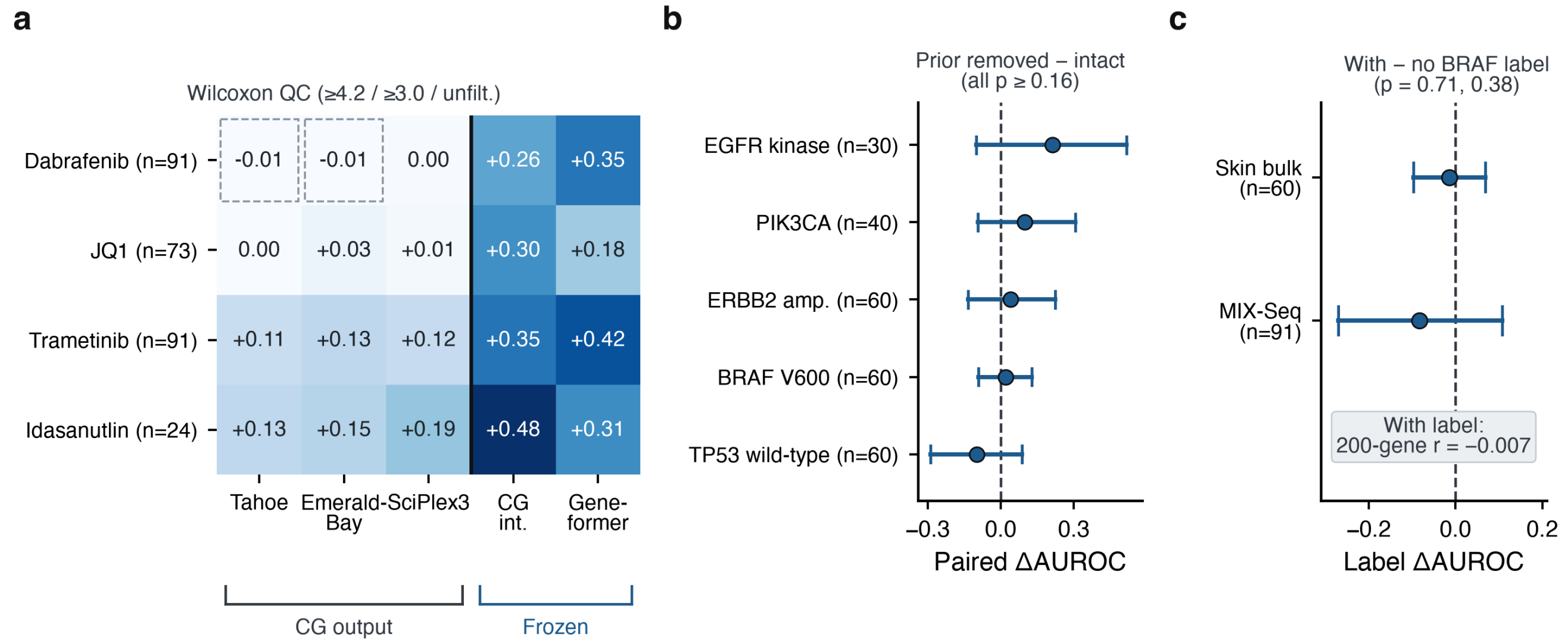

**Fig. 2 | Three within-model ablations rule out ExpressionDecoder, the global prior and genotype labels.** **a**, Heatmap (dashed borders mark values below 0) of the single-cell decoder swap across the Wilcoxon QC gradient (Tahoe $\geq 4.2$, EmeraldBay $\geq 3.0$ and unfiltered SciPlex 3) contrasted against frozen CellGemma baseline internal state and Geneformer. **b**, Paired ΔAUROC (Prior removed minus Prior intact, 95% bootstrap CIs) across all five admitted PRISM contrasts (all $p = 0.16–0.67$). **c**, Pre-registered 2×2 dabrafenib genotype-label factorial (with minus without *BRAF* label) on bulk skin lines ($n = 60$, $p = 0.71$) and MIX-Seq ($n = 91$, $p = 0.38$).

Three pre-registered within-model ablations ruled out inference-time artefacts as the source of collapse (Fig. 2a–c and Extended Data Table 1). To test whether expression decoding caused the bottleneck, we held the backbone and native 10x MIX-Seq inputs fixed across 279 pairs (dabrafenib, JQ1, trametinib and idasanutlin) while swapping the Tahoe-100M decoder for the less-filtered EmeraldBay and unfiltered SciPlex 3 decoders (Fig. 2a). Neither alternative restored cross-cell specificity, whereas probing CellGemma's own frozen baseline internal state on those exact runs jumped immediately to +0.26 through +0.48, matching or exceeding Geneformer. The bottleneck therefore lies upstream of ExpressionDecoder.

We next asked whether the dataset-level global prior masked cell-specific predictions across all five admitted PRISM contrasts at full sample size (Fig. 2b). Removing the global prior yielded no statistically significant gain: all five paired bootstrap confidence intervals crossed zero, and none of the four collapsed contrasts recovered (Extended Data Table 1).

Finally, a two-by-two dabrafenib design tested whether CellGemma relies on explicit genotype labels in the prompt (Fig. 2c). Neither stripping *BRAF* V600 labels from bulk skin profiles nor injecting explicit *BRAF* V600/wild-type labels into MIX-Seq significantly altered pathway discrimination, and 200-gene cross-cell residual correlation remained effectively zero even when the genotype label was supplied explicitly (Extended Data Table 1).

## Active-only curation, Pearson Δ shrinkage and the decoder zero-expression floor drive the failure

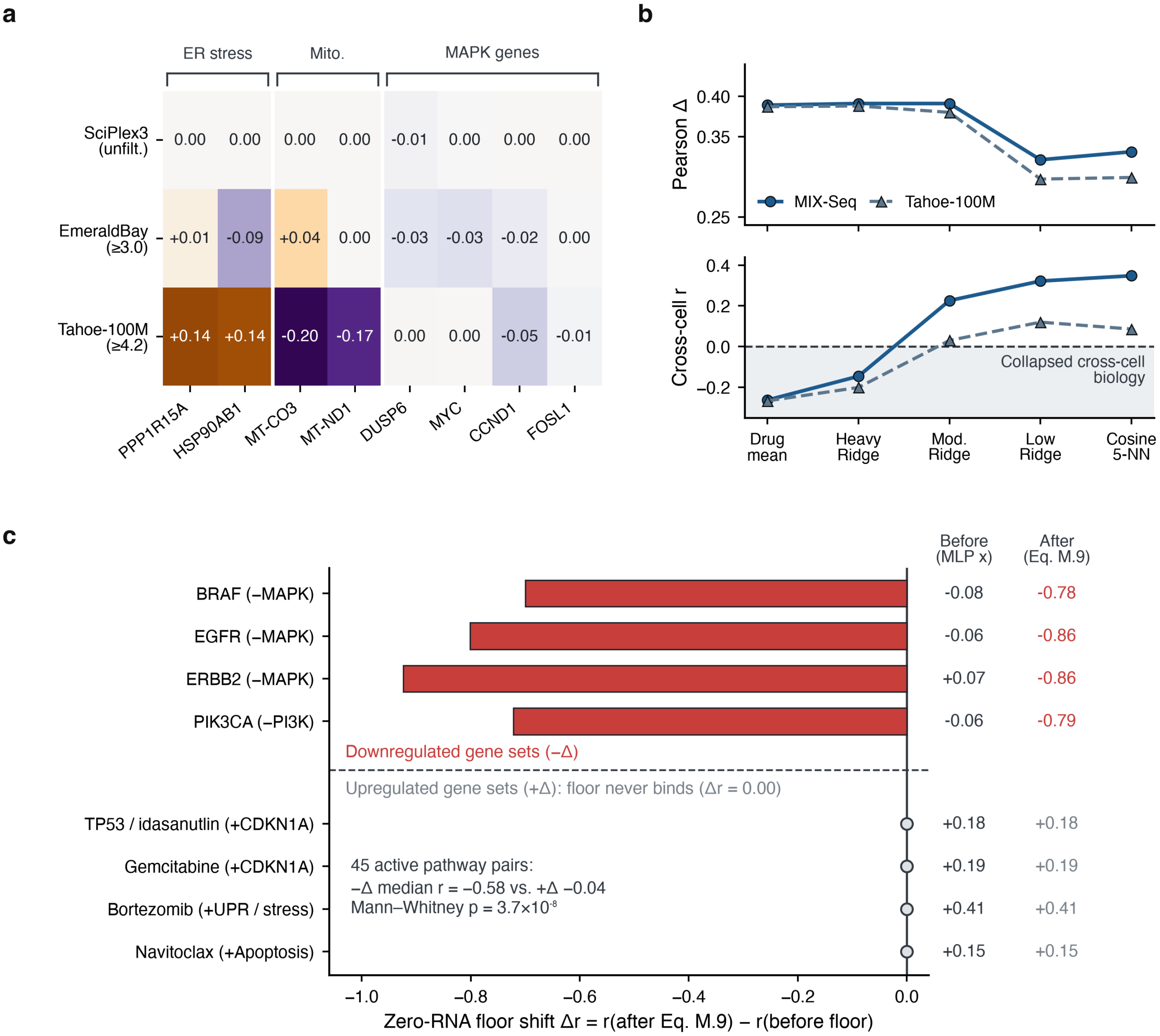

**Fig. 3 | Active-only curation, Pearson Δ shrinkage and the Equation M.9 zero-RNA floor explain collapse.** **a**, Heatmap of CellGemma's released global priors across SciPlex 3 (unfiltered), EmeraldBay ($\geq 3.0$) and Tahoe-100M ($\geq 4.2$) for representative ER stress, mitochondrial and MAPK genes ($L_2$ norm 0.46 to 0.84 to 1.18; 10-gene MAPK mean ramps 131×). **b**, Shrinkage sweep on MIX-Seq (dark blue) and Tahoe-100M (dashed slate): Pearson Δ (top) favors heavy shrinkage, whereas cross-cell $r$ (bottom) flips sharply from negative to positive as shrinkage is relaxed. **c**, Equation M.9 zero-RNA floor shift ($\Delta r = r(\text{after Eq. M.9}) - r(\text{before floor})$) across eight gene programs (UPR, unfolded protein response): downregulated ($-\Delta$) programs incur large negative shifts whereas upregulated ($+\Delta$) programs remain at $\Delta r = 0.00$ (Mann–Whitney $U = 489$, $p = 3.71 \times 10^{-8}$ across 45 active pathway pairs).

Direct inspection of CellGemma's released decoder priors, controlled interventions and weight replay established three mechanisms underlying generative collapse and below-chance inversions (Fig. 3a–c and Extended Data Table 1). During Stage 2 supervised fine-tuning, active-only quality-control filtering discarded 91.0% of perturbation profiles globally—including 94.2% of Tahoe-100M and 45.0% of LINCS L1000—to remove inert exposures while leaving SciPlex 3 unfiltered[15]. Auditing the released global priors across this filtering gradient revealed a 131× amplification of average MAPK suppression alongside rising universal endoplasmic-reticulum stress and mitochondrial collapse (Fig. 3a). In Tahoe-100M, shared drug means already explain over half of top-gene variance across targeted drugs (Extended Data Fig. 1) amid cross-plate reliability fourfold noisier than MIX-Seq (Extended

Data Fig. 2). Imposing active-only 50% filtering onto MIX-Seq nearest-neighbor baselines cut pan-drug specificity by 42% and reduced *TP53* wild-type discrimination while inflating high-signal *BRAF* V600 sensitivity (Extended Data Fig. 2 and Extended Data Table 1), reproducing CellGemma's asymmetric failure signature.

Next, sweeping L2 regularization from the cell-agnostic drug mean through heavy-to-light Ridge to nearest-neighbor decoding showed that optimizing Pearson $\Delta$ directly suppresses cross-cell contrast (Fig. 3b). On both MIX-Seq and Tahoe-100M, heavy shrinkage maximized Pearson $\Delta$ while collapsing over 90% of cross-cell residual variance and driving pathway cross-cell correlation negative. Relaxing shrinkage modestly lowered Pearson $\Delta$ while lifting residual variance recovery more than sixfold, flipping cross-cell correlation strongly positive and restoring both *BRAF* V600 and *TP53* wild-type discrimination (Fig. 3b and Extended Data Table 1).

To explain why downregulated contrasts inverted below chance while upregulated programs did not, we replayed Tahoe-100M decoder weights over all 302 saved raw token strings (Fig. 3c and Extended Data Figs. 3–5). Before decoding, raw discrete gene tokens sat near chance on *EGFR* kinase domain, *PIK3CA* hotspot and *TP53* wild-type. To enforce non-negative RNA abundance, CellGemma's ExpressionDecoder applies an exponential zero-expression floor transform—Equation M.9 of the CellGemma technical report[15] (Methods, equation (1))—that compresses negative residual shifts smoothly toward zero expression while leaving positive shifts linear (Extended Data Fig. 5). At Tahoe-100M's library depth, 65–91% of negative-shift pathway entries sit in hard clipping (Extended Data Fig. 4). Although unclipped decoder outputs were uncorrelated with baseline expression, Equation M.9 induced large negative baseline correlations (−0.70 to −0.92) across all four downregulated programs while leaving all four upregulated programs unchanged at 0.00 ($p = 3.71 \times 10^{-8}$; Fig. 3c).

Within individual cells, downregulated genes correlated strongly negatively with baseline expression (−0.835 to −0.752), whereas upregulated genes in the same cell correlated weakly positively (+0.035 to +0.228; paired Wilcoxon $p \leq 1.9 \times 10^{-9}$ in all six contrasts; Table 2 and Extended Data Fig. 3a). Because a genuinely selective model is immune to a physical zero-expression floor, inversions occur only when a model emits generic negative-shift gene lists regardless of cellular sensitivity. Exact per-gene analytic inversion removed the *ERBB2* missense negative-control inversion and aligned *BRAF* V600 onto raw tokens (Table 2 and Extended Data Fig. 3b), with baseline-residualized scoring yielding matching corrections across all contrasts.

## Bypassing generation rescues MIX-Seq specificity and resistant-tumor drug repurposing

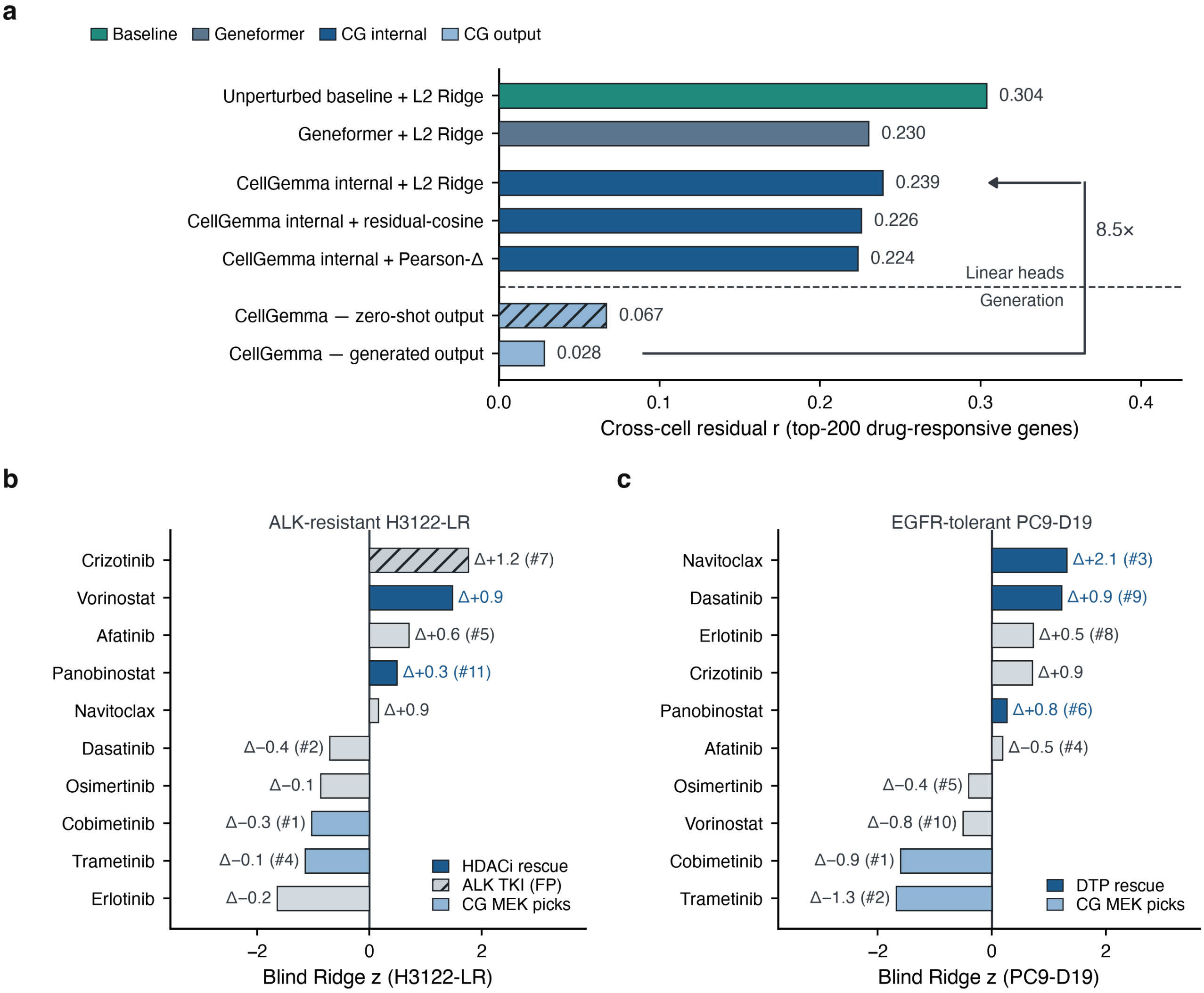

**Fig. 4 | Bypassing generation restores MIX-Seq specificity and blind resistant-tumor drug repurposing.** **a**, Rescue ladder on MIX-Seq (14 runs, five-fold CV): linear heads on frozen CellGemma internal states restore cross-cell specificity (8.5× rescue with L2 Ridge), while unperturbed baseline plus L2 Ridge remains highest. **b**, Blind acquired-resistance repurposing on *EML4–ALK* H3122-LR (`GSE81487`, 10 PRISM-calibrated drugs, zero H3122 training data; parenthetical ranks denote CellGemma generation ranks): the frozen hidden-state Ridge probe elevates HDAC inhibitors and demotes generic MEK picks, while flagging same-class crizotinib (hatched gray, ALK TKI false positive). **c**, Exact same blind 559-line probe on *EGFR*-mutant drug-tolerant persisters (DTP, PC9-D19, `GSE149383`): elevates established DTP vulnerabilities (navitoclax, dasatinib and panobinostat) while EGFR and MEK inhibitors decline.

Because CellGemma-E4B's frozen penultimate hidden states preserve cellular biology upstream of <|turn>model, replacing autoregressive decoding with a lightweight linear head rescued performance under matched cross-validation without retraining (Fig. 4a–c). Across all 14 MIX-Seq runs, Pearson-Δ, Residual-Cosine and closed-form L2 Ridge heads trained on frozen penultimate states all restored cross-cell specificity (Fig. 4a and Table 1). L2 Ridge reached +0.239—an 8.5× rescue over generated nearest-neighbor outputs and a 3.6× gain over zero-shot generation (11 of 14 wins, $p = 1.71 \times 10^{-3}$)—while simultaneously reaching 0.784 Pearson Δ, surpassing both generated outputs and the leave-one-out drug mean. Consistent with Fig. 1a, L2 Ridge on unperturbed baseline expression (+0.304) remained highest overall.

To test translational utility in drug-resistant cancer models, we audited drug repurposing in paired parental and lorlatinib-resistant *EML4–ALK* H3122 lung cancer cells[33], where experimental validation established the histone deacetylase inhibitor panobinostat as a rescue therapy (Fig. 4b and Extended Data Table 2). Official CellGemma-E4B generation recycled the same pan-active MEK shortlist in resistant cells as in parental cells, ranked lorlatinib below DMSO and placed panobinostat last (11 of 11). We trained a closed-form L2 Ridge probe on frozen penultimate hidden states across 559 DepMap–PRISM cell lines—completely blind to both resistance cohorts—retaining the ten compounds clearing a pre-specified PRISM calibration threshold (Extended Data Table 2). Applied blindly to lorlatinib-resistant H3122 cells, the hidden-state probe elevated histone deacetylase inhibitors (vorinostat and panobinostat) alongside navitoclax while demoting CellGemma's generic MEK picks (cobimetinib and trametinib) to the bottom of the panel. Importantly, the blind probe also exposed a clear boundary condition of PRISM-trained readouts: it ranked the first-generation ALK/MET inhibitor crizotinib first (Fig. 4b, hatched bar), a same-class false positive reflecting pan-cancer MET and epithelial-to-mesenchymal correlation in PRISM where acquired ALK-resistant lines are absent. By comparison, an identically trained L2 Ridge model on unperturbed baseline expression also shifted vorinostat and panobinostat upward relative to parental cells while demoting MEK inhibitors and avoiding the crizotinib false positive, although its absolute histone deacetylase inhibitor z-scores remained negative (Extended Data Table 2). Any PRISM-trained repurposing probe must therefore exclude cross-resistant inhibitors of the already-escaped oncogene.

We replicated both generative failure and blind rescue in an independent *EGFR*-mutant erlotinib drug-tolerant persister timecourse comparing parental and day-19 erlotinib-treated PC9 cells[34] (Fig. 4c and Extended Data Table 2). CellGemma-E4B generation again recycled identical MEK hits (cobimetinib and trametinib), scored erlotinib below DMSO and ranked vorinostat last. Applying the exact same blind 559-line hidden-state probe surfaced established persister vulnerabilities at the top of the panel—navitoclax, dasatinib and panobinostat—while EGFR and MEK inhibitors declined sharply, and an identically trained baseline-expression Ridge model achieved matching or higher z-scores for the same top persister vulnerabilities (Fig. 4c and Extended Data Table 2).

## Discussion

Probing every stage of CellGemma-E4B's representation hierarchy resolves how a 4.5-billion-parameter virtual cell can achieve strong headline Pearson $\Delta$ recovery while degrading its own baseline input nearly ninefold on cross-cell specificity. Stage 1 pretraining on 564 million single cells produced an encoder that preserves most cellular state present in unperturbed baseline expression and outperforms Geneformer, without adding cross-cell predictive signal beyond baseline expression itself (Table 1). That cellular state remains intact at `<|turn>model` on baseline-only prompts and across sequence-averaged full-prompt tokens, yet collapses sharply at the position-matched `<|turn>model` boundary token once perturbation conditioning is introduced (Fig. 1a,b). The CellGemma technical report[15] specifies that Stage 2 fine-tuning updates all backbone parameters by minimizing negative log-likelihood over target tokens while masking input tokens (Section M.1.2). Positions under direct target-prediction supervision therefore reorganize much more strongly than prompt tokens. On heavily filtered Tahoe-100M—where inert exposures were removed and shared drug means dominate amid noisy cross-plate replicates—this asymmetry is consistent with `<|turn>model` routing primarily from drug, SMILES and global-prior tokens while compressing away cross-cell differences before decoding.

These findings also reconcile the recent virtual-cell benchmarking debate. Aggregate metrics such as Pearson $\Delta$ and Normalized Recovery went unchallenged because they reward drug-mean shrinkage (Fig. 3b) and average across splits where average drug effects are genuinely informative, echoing systematic-variation confounding in Systema[23] and Simpson's paradox in DrEval[24]. CellGemma's own benchmarks[15] already hinted at this behavior, with performance dropping sharply on unfiltered SciPlex 3 and gaining little over Mean Shift on unseen LINCS L1000 cell lines. That pattern aligns with cross-context variance compression reported across 13 perturbation models[20] and with Tahoe-100M reliability limits[30,31]. Auditing on MIX-Seq—where a 0.701 replicate ceiling rules out assay noise—while probing internal representations reconciles both sides of the debate[17,27]: large-scale pretraining preserves rich cellular representations inside frozen penultimate hidden states, whereas active-only autoregressive fine-tuning discards them at the generation boundary.

Several limitations define the scope of this study. We focused in depth on a single perturbation foundation model (CellGemma-E4B) alongside frozen Geneformer, so whether comparable generation-boundary compression occurs in other perturbation-scale architectures remains to be tested. In addition, although decoder weight replay and controlled baseline interventions isolate active-only filtering, shrinkage and zero-expression floor clipping, directly re-fine-tuning the 4.5-billion-parameter backbone without active-only curation or performing causal activation patching at `<|turn>model` was outside the scope of this audit. Finally, regularized linear probes on frozen internal states are not zero-shot predictors for unprofiled compounds because they require a reference drug-sensitivity panel, and our acquired-resistance analyses evaluate two paired cell-line models rather than clinical patient cohorts.

Because unperturbed baseline expression alone and the random-forest baseline of McFarland et al.[35] outperform a 4.5-billion-parameter generative virtual cell on identical inputs and splits (Tables 1 and 2), future perturbation models must clear their own input vector and classical baselines under strictly matched regimes. Our findings point directly to three practical remedies. Perturbation fine-tuning should retain matched inert and resistant exposures rather than filtering them away, allowing models to learn non-response alongside activation. Benchmarks and training objectives should adopt cross-cell residual correlation alongside Pearson $\Delta$ as a co-primary metric anchored against unperturbed baseline expression, classical baselines and cross-experiment replicate ceilings. Finally, decoding continuously from preserved hidden states restores cross-cell specificity without retraining, and whenever Equation M.9 outputs are compared across cells, baseline-residualized or analytically inverted shifts should be used so the physical zero-expression floor cannot confound rankings.

## Methods

### CellGemma-E4B architecture, training regime and ExpressionDecoder

CellGemma-E4B (`google/cellgemma-e4b`)[15] is a 4.5-billion-effective-parameter autoregressive transformer based on Gemma 4 (2,560-dimensional hidden state) extended with 19,881 gene-native tokens (18,385 overlapping expressed genes in our benchmark). Unperturbed transcriptomes are encoded as rank-ordered lists of the top-1,000 expressed genes (`Source:` prompt), paired with drug name, canonical SMILES, optional cell or lineage metadata, and either the dataset-level population prior (Table M.2 of ref. 15, Mean Global regime) or no prior (Unconditioned / Prior removed regime). Stage 1 pretraining covers 564 million single-cell profiles (500 billion tokens). Stage 2 supervised fine-tuning updates all backbone parameters across ten perturbation corpora (15,905 perturbations, 235 cell lines, 20 tissue lineages) by minimizing negative log-likelihood over target tokens while masking input tokens (Section M.1.2, p. 23 of ref. 15), following active-only quality-control filtering that removes 91.0% of profiles globally (94.2% of Tahoe-100M at Wilcoxon $\geq 4.2$ and 45.0% of LINCS L1000 at $|\mathrm{LFC}| \geq 2.0$, leaving SciPlex 3 unfiltered).

During inference, the model emits signed discrete gene shift tokens (+G upregulated, −G downregulated) following `<turn|>\n<|turn>model\n`. Dataset-specific MLP heads (ExpressionDecoder: `decoders/tahoe`, `decoders/emeraldbay`, `decoders/sciplex`) map token features and baseline expression $x_{\mathrm{base},\,g}$ (rescaled to exact library depths from Table M.4 of ref. 15: $S$ = 1,543, 1,988 and 1,063) to a pre-clip residual shift $\tilde{\delta}_{\mathrm{res},\,g}$ (denoted $x$ in decoder audits). To preserve physical non-negativity of RNA abundance, CellGemma's zero-RNA floor transform (Equation M.9 of ref. 15, with $\varepsilon = 10^{-6}$) leaves positive shifts ($\tilde{\delta}_{\mathrm{res},\,g} > 0$) linear while smoothly compressing negative shifts ($\tilde{\delta}_{\mathrm{res},\,g} \leq 0$) toward the zero-expression floor:

$$\hat{\delta}_{\mathrm{res},g} = (x_{\mathrm{base},g} + \varepsilon)[\exp(\frac{\tilde{\delta}_{\mathrm{res},g}}{x_{\mathrm{base},g} + \varepsilon}) - 1]. \tag{1}$$

Under the Mean Global regime, final predicted log-fold change combines the decoded residual shift with the dataset's global mean prior (`mean_delta_global.json`).

### Variable definitions, primary endpoint and evaluation regimes

Let $i \in C_d$ index cancer cell lines profiled under drug or experiment $d$ and $g \in \{1, ..., G\}$ index expressed protein-coding genes ($G = 18,385$). Unperturbed baseline expression is defined from pseudobulk UMI counts $c_{i,g}$ (or linear bulk TPM) rescaled to Table M.4 library depth $S$ as $x_{\text{base},i,g} = \log(1 + c_{i,g} \cdot S / \Sigma_{g'} c_{i,g'})$. Observed and predicted perturbation shifts are $\Delta_{i,d,g} = x_{\text{treated},i,d,g} - x_{\text{base},i,g}$ and $\hat{\Delta}_{i,d,g}$, with cross-cell drug mean $\bar{\Delta}_{\cdot,d,g} = |C_d|^{-1} \Sigma_{i \in C_d} \Delta_{i,d,g}$. For each experiment $d$, the top-200 drug-responsive genes ($G_{200,d}$) are the 200 genes with largest $|\bar{\Delta}_{\cdot,d,g}|$; because no statistical differential-expression test is applied, we refer to $G_{200,d}$ strictly as top-200 drug-responsive genes.

Conventional Pearson $\Delta$ is the mean across cells $i \in C_d$ of $\text{corr}_g(\hat{\Delta}_{i,d,g}, \Delta_{i,d,g})$ over $g \in G_{200,d}$ (or all genes). Our pre-specified primary endpoint, cross-cell residual correlation, subtracts each drug's cross-cell mean per gene to form observed residuals $\tilde{\Delta}_{i,d,g} = \Delta_{i,d,g} - \bar{\Delta}_{\cdot,d,g}$ and predicted residuals $\tilde{\hat{\Delta}}_{i,d,g} = \hat{\Delta}_{i,d,g} - \bar{\hat{\Delta}}_{\cdot,d,g}$, and computes their pooled Pearson correlation across all $(i, g) \in C_d \times G_{200,d}$ (with an all-gene variant reported alongside). Any cell-agnostic drug mean scores identically 0.000. Pathway-level scores (MAPK, p53, PI3K, apoptosis and E2F) average decoded shifts across canonical pathway gene sets over $n = 3$ (MIX-Seq and decoder-swap runs) or $n = 5$ (PRISM, ablation and resistance runs) stochastic draws at $T = 0.7$, negated for inhibitory signatures (MAPK and PI3K) so higher values denote stronger predicted response; raw token scores denote the decoder-free net signed token count (#+G − #−G) per pathway.

All analyses strictly separate three non-interchangeable regimes: in-domain five-fold cross-validation holding out 20% of cell lines per fold within each MIX-Seq experiment or PRISM contrast; zero-shot cross-dataset inference (CellGemma-E4B zero-shot and cell-line-disjoint Tahoe-100M → MIX-Seq cosine 5-NN requiring zero shared cell lines and zero MIX-Seq labels); and the cross-experiment biological replicate ceiling computed strictly across MIX-Seq's three independent trametinib experiments (pairwise shared cell lines $n = 7$, 24 and 21; top-200 95% CI [0.641, 0.740], MAPK ceiling 0.891) at $S = 1,543$.

### External benchmarks and model-free eligibility criteria

All external cohorts were pre-specified prior to inference using three model-free criteria: significant ground-truth viability separation in Broad PRISM ($p < 0.05$, AUROC $\geq 0.70$), positive cross-experiment biological replicate agreement and at least 80% statistical power. In MIX-Seq[35], screening all 13 oncology compounds excluded BRD-3379 for lacking a public canonical RDKit SMILES, admitting 12 drugs, 14 experiments, 169 cell lines and 766 QC-passing drug–cell pairs (six overlapping Tahoe-100M and L1000, five L1000-only and one strict-OOD compound, AZD5991).

For orthogonal drug-sensitivity evaluation, DepMap 24Q4 bulk $\log_2(\text{TPM} + 1)$ profiles were rescaled to $S = 1,543$ and paired with Broad PRISM Primary Repurposing log-fold viability (negated so higher values denote stronger cell killing)[36]. Five of six DepMap genotype–drug contrasts passed eligibility criteria: *EGFR* kinase domain (osimertinib, aa 709–979, $n = 30$, PRISM $n = 26$), *TP53* wild-type (idasanutlin, $n = 60$, positive class = *TP53* wild-type), *BRAF* V600 (dabrafenib, $n = 60$, PRISM $n = 36$), *PIK3CA* hotspot (alpelisib, $n = 40$, PRISM $n = 24$) and *ERBB2* amplified (tucatinib, $n = 60$, PRISM $n = 55$). *ERBB2* missense (tucatinib, $n = 52$, PRISM $n = 40$, AUROC 0.497, $p = 0.989$) failed viability gating and was quarantined pre-inference as a negative control. Acquired-resistance validation cohorts comprised `GSE81487` (*EML4–ALK* parental versus lorlatinib-resistant H3122 cells)[33] and `GSE149383` (*EGFR*-mutant parental versus day-11 and day-19 erlotinib-treated PC9 drug-tolerant persisters)[34], normalized identically to $S = 1,543$.

### Generative inference, hidden-state extraction and baseline parity

All generative CellGemma-E4B runs used `google/cellgemma-e4b` (`bfloat16` precision, vLLM 0.34.0) with official ExpressionDecoder heads (`decoders/tahoe`, `decoders/emeraldbay`, `decoders/sciplex`) and verbatim prompt templates from Table M.2 of ref. 15 (`Mean Global` and `Unconditioned`). Deterministic ($T = 0.0$) and stochastic en-semble ($T = 0.7$) draws were reconstructed via Equation M.9 while retaining raw `+G/−G` token strings for downstream replay.

To probe internal representations without generation, we loaded `google/cellgemma-e4b` in Hugging Face `transformers` (`bfloat16`) and extracted penultimate (2,560-dimensional) and final-layer hidden states across two prompt sets: all 826 unique baselines (486 benchmark cell lines, H3122, PC9 and 335 additional PRISM lines) using baseline-only prompts containing the top-1,000 expressed genes (`Source:` prompt terminated by `<turn|>\n<|turn>model\n`, extracting both token-averaged and final-token penultimate states), and all 1,068 full perturbation prompts (766 MIX-Seq and 302 PRISM) terminating with identical control tokens (extracting token-averaged penultimate, final-token penultimate and final-layer states immediately prior to the first generated token). Frozen Geneformer embeddings (`Geneformer-V2-104M_CLcancer`, 1,152-dimensional, penultimate layer mean-pooled over expressed genes)[7] were extracted identically on all 826 baselines.

To enforce zero label leakage and dimensionality parity, all top-1,000 highly variable gene selections used unperturbed baseline variance strictly inside each cross-validation training fold. Removing gene selection entirely or matching dimensionality via fold-internal PCA-20 preserved the identical hierarchy (Table 1). Although generated-output 5-NN operates on 11 pathway and token features, comparing token-averaged and final-token full-prompt states against baseline-only final-token states matches exact 2,560-dimensional vectors from the same backbone, confirming that the 2.7× collapse ($p = 1.22 \times 10^{-4}$) occurs at full hidden dimensionality prior to decoding. In all 5-NN evaluations, cosine similarity was computed strictly between held-out and training-fold cells to average training neighbors' observed shifts. The random-forest baseline of McFarland et al.[35] (200 trees, square-root feature subsampling) used identical five-fold splits on MIX-Seq (top-200 drug-responsive genes) and PRISM (fold-internal top-1,000 highly variable genes).

### Within-model ablations, causal perturbations and Equation M.9 replay

In the decoder-swap ablation, we held the CellGemma backbone and native 10x MIX-Seq baselines fixed across 279 pairs (dabrafenib, JQ1, trametinib [$n = 91$] and idasanutlin) while swapping `decoders/tahoe` ($S = 1{,}543$) for `decoders/emeraldbay` ($S = 1{,}988$) and `decoders/sciplex` ($S = 1{,}063$). In the prior-removal ablation, we compared `Unconditioned` (`Prior removed`) against `Mean Global` (`Prior intact`) across all five admitted PRISM contrasts at full $n$, and toggled explicit *BRAF* V600/wild-type labels in a 2×2 dabrafenib factorial across bulk skin lines ($n = 60$) and MIX-Seq dabrafenib ($n = 91$).

To test causal mechanisms, we swept L2 Ridge regularization ($\alpha = 10^5$ to 50) and cosine 5-NN across unseen cell lines on MIX-Seq (169 lines × 15 drugs) and Tahoe-100M (47 lines × 19 drugs), recording Pearson $\Delta$, pathway cross-cell $r$ and residual standard-deviation recovery. Active-only curation was perturbed causally by dropping the bottom 50% lowest-response training cells per drug in MIX-Seq cosine 5-NN folds. CellGemma's released global priors (`sciplex`, `emeraldbay`, `tahoe`) were audited directly for $L_2$ norms and pathway means. For Equation M.9 audits, all 302 saved raw `+G/−G` token strings across all six PRISM contrasts were replayed through `decoders/tahoe` to separate pre-clip MLP shift $\tilde{\delta}_{\text{res}, g}(x)$, clipping argument $u = \tilde{\delta}_{\text{res},g} / (x_{\text{base},g} + \varepsilon)$ (hard clipping: $u \leq -1.0$) and decoded shift $\hat{\delta}_{\text{res}, g}$. Exact per-gene analytic inversion recovered $\tilde{\delta}_{\text{res},g} = (x_{\text{base},g} + \varepsilon) \log(1 + \hat{\delta}_{\text{res},g} / (x_{\text{base},g} + \varepsilon))$ for negative shifts, and within-cell correlations between $x_{\text{base}}$ and output log-fold change were compared between downregulated (−G) and upregulated (+G) genes per cell.

### Constructive linear-head rescue and blind repurposing

On frozen CellGemma baseline penultimate representations (2,560-dimensional, five-fold CV across all 14 MIX-Seq runs), we compared closed-form L2 Ridge ($\alpha = 500$) against gradient-trained linear heads directly optimizing Pearson $\Delta$ or drug-mean-subtracted Residual-Cosine. For blind resistant-tumor drug repurposing, closed-form L2 Ridge ($\alpha = 1{,}000$) was fit on frozen CellGemma penultimate states—and in parallel on unperturbed baseline expression—across 559 DepMap–PRISM cell lines (zero `GSE81487` or `GSE149383` samples), z-scored against each drug's five-fold out-of-fold PRISM distribution and restricted to the ten drugs clearing a model-free calibration threshold (PRISM five-fold CV $r \geq 0.10$; excluding uncalibrated alectinib [$r = 0.023$] and lorlatinib [$r = 0.001$]). Applied blindly to parental versus lorlatinib-resistant H3122 cells and parental versus day-19 erlotinib-treated PC9 cells, drug shifts are reported as $\Delta z = z_{\text{resistant}} - z_{\text{parental}}$.

### Statistical analysis

Single-contrast AUROCs, paired ΔAUROC ablations and MIX-Seq cross-experiment ceilings (recomputing drug means and top-200 drug-responsive genes inside every resample) used 2,000 cell-line bootstrap resamples to obtain percentile 95% confidence intervals and two-sided paired bootstrap $p$-values. Paired across-experiment comparisons ($n = 14$ runs) used exact two-sided Wilcoxon signed-rank tests. Equation M.9 $+\Delta$ versus $-\Delta$ pathway comparisons ($n = 45$ active pairs) used two-sided Mann–Whitney $U$ tests.

## Data Availability

All datasets analyzed in this study are publicly available: CellGemma-E4B weights and ExpressionDecoder artifacts (`google/cellgemma-e4b` on Hugging Face)[15], Geneformer (`ctheodoris/Geneformer`, `Geneformer-V2-104M_CLcancer`)[7], MIX-Seq native 10x single-cell perturbation counts (Figshare)[35], DepMap 24Q4 expression and mutation tables and Broad PRISM Primary Repurposing viability (`depmap.org`)[36], Tahoe-100M (`tahoebio/Tahoe-100M`)[29], and acquired-resistance cohorts `GSE81487` (H3122-LR)[33] and `GSE149383` (PC9-DTP)[34] via NCBI GEO. All audited source-data tables underlying Figs. 1–4 and Extended Data Figs. 1–6 are provided in the accompanying repository.

## Code Availability

All audit, hidden-state extraction, baseline parity, causal perturbation, Equation M.9 replay, figure-generation and automated manuscript-verification scripts are publicly available under an MIT license at https://github.com/allkure/cellgemma-audit.

## Competing Interests

The author declares no competing interests.

# Extended Data Figures

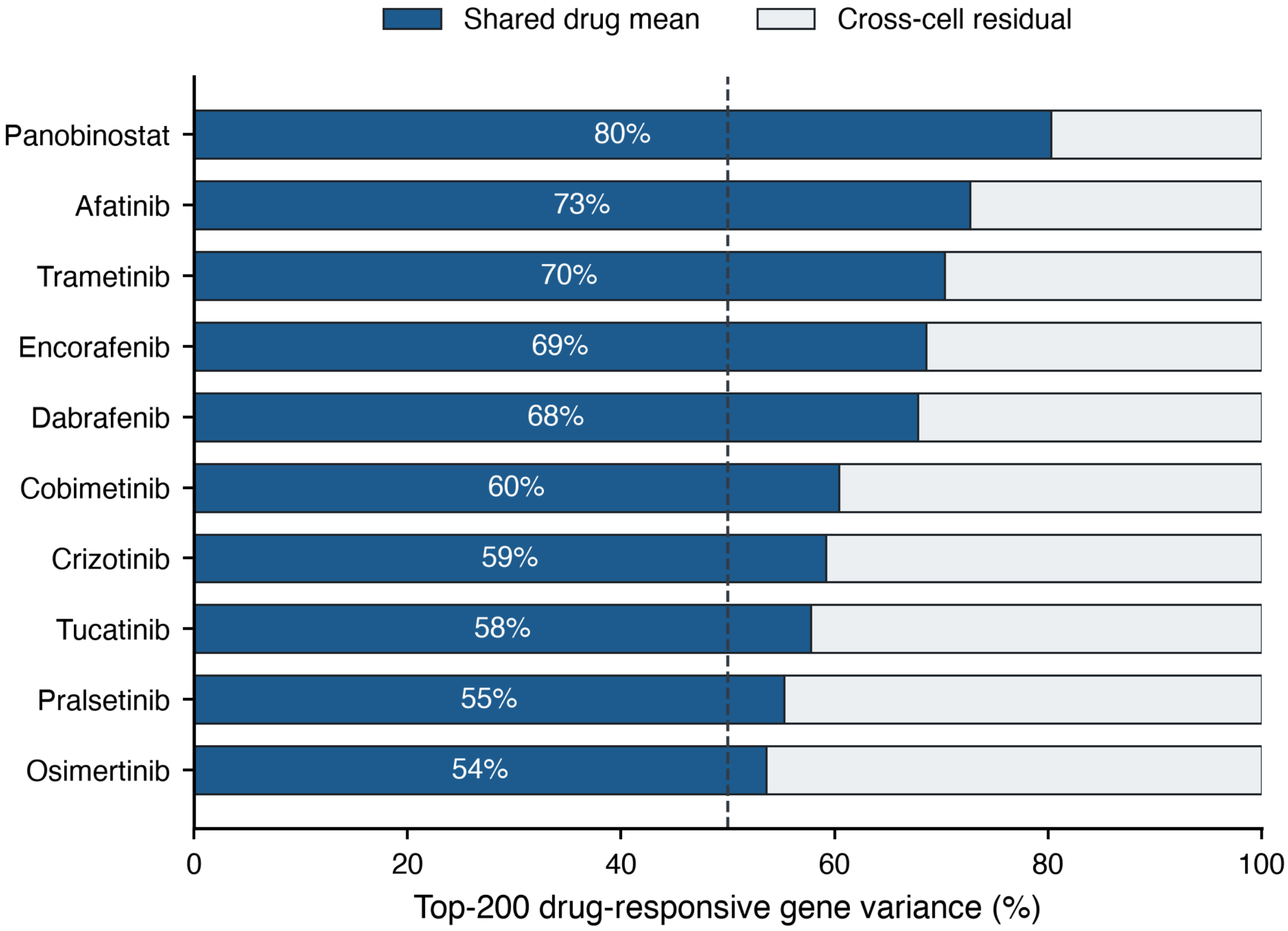

**Extended Data Fig. 1 | Tahoe-100M 5 µM variance decomposition.** Stacked variance split across top targeted oncology drugs showing 54–80% shared drug-mean variance across top-200 drug-responsive genes (mean 55.1%, LOO $r = 0.665$).

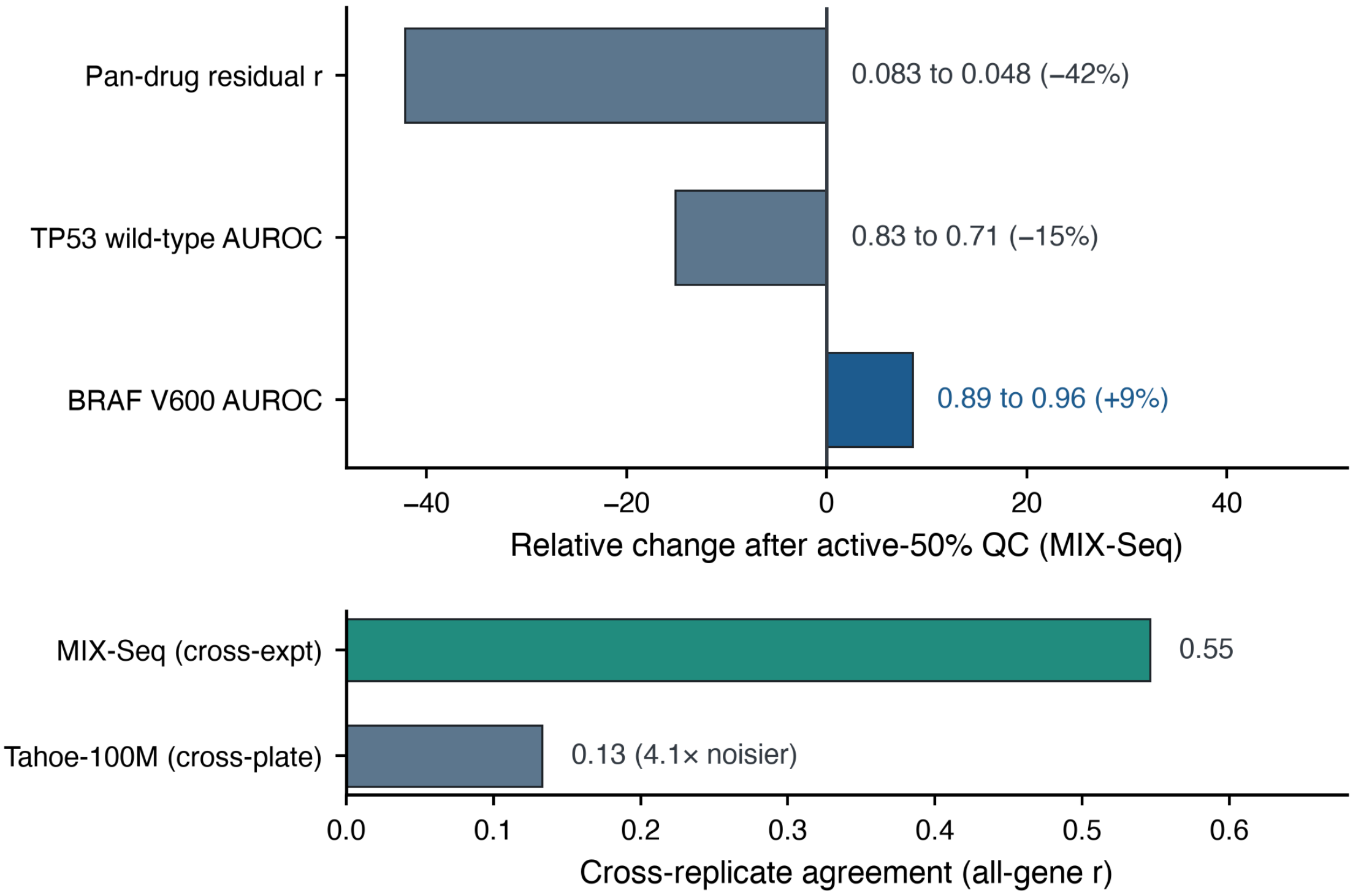

**Extended Data Fig. 2 | Active-only 50% QC audit and cross-replicate agreement.** Top, relative percentage change on MIX-Seq cosine 5-NN after imposing per-drug active-only 50% filtering. Bottom, cross-replicate all-gene agreement (MIX-Seq cross-experiment 0.55 versus Tahoe-100M cross-plate 0.13, 4.1× noisier).

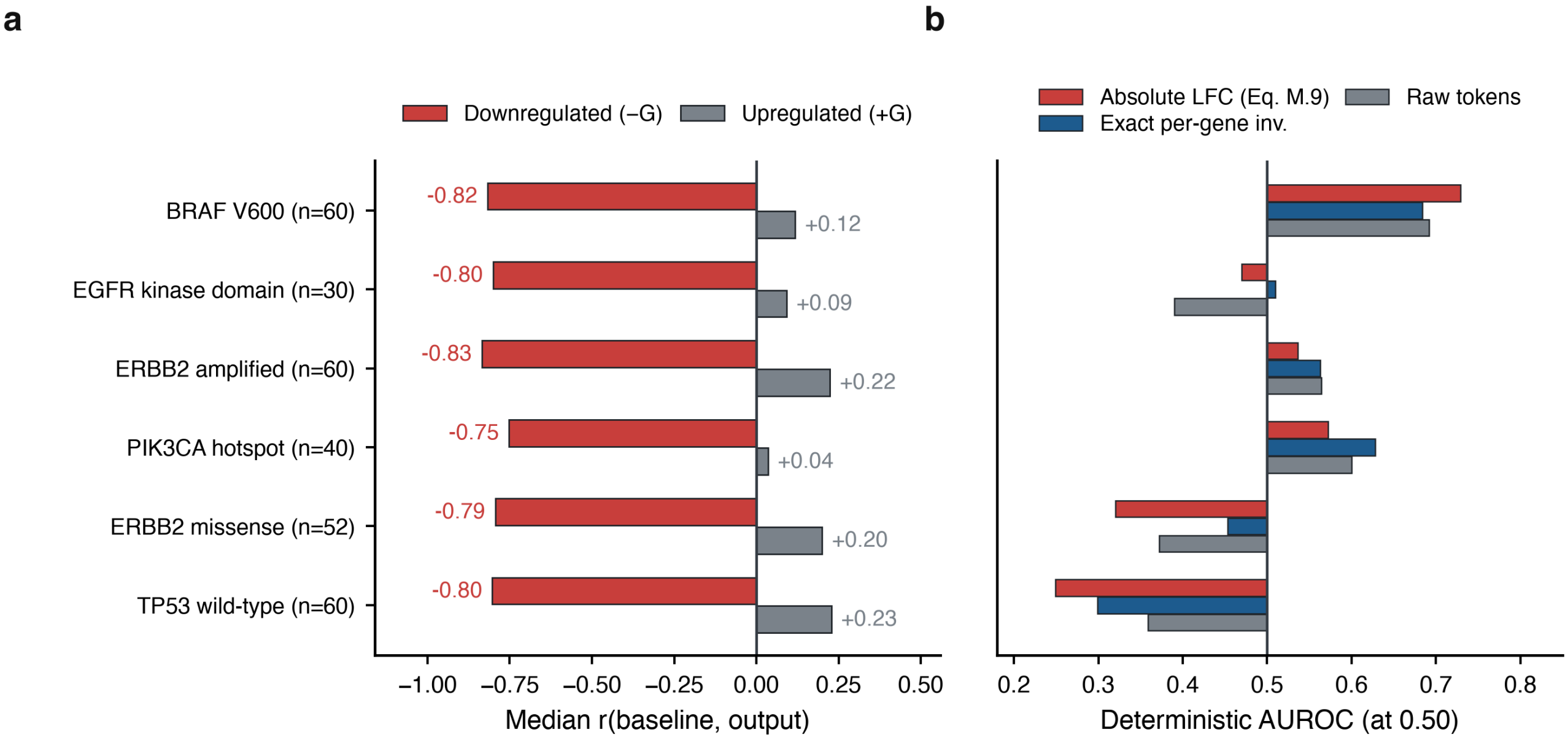

**Extended Data Fig. 3 | Exact per-gene paired downregulated versus upregulated split and analytic Equation M.9 inversion. a**, Within-cell median $r(\text{baseline}, \text{output})$ across 302 saved raw token strings separates downregulated (−G, red) from upregulated (+G, gray) genes inside the same cell ($p \leq 1.9 \times 10^{-9}$ in 6/6 contrasts). **b**, Deterministic AUROC comparing Equation M.9 absolute LFC (red), exact per-gene analytic inversion (pre-clip MLP shift, dark blue) and decoder-free raw tokens (gray).

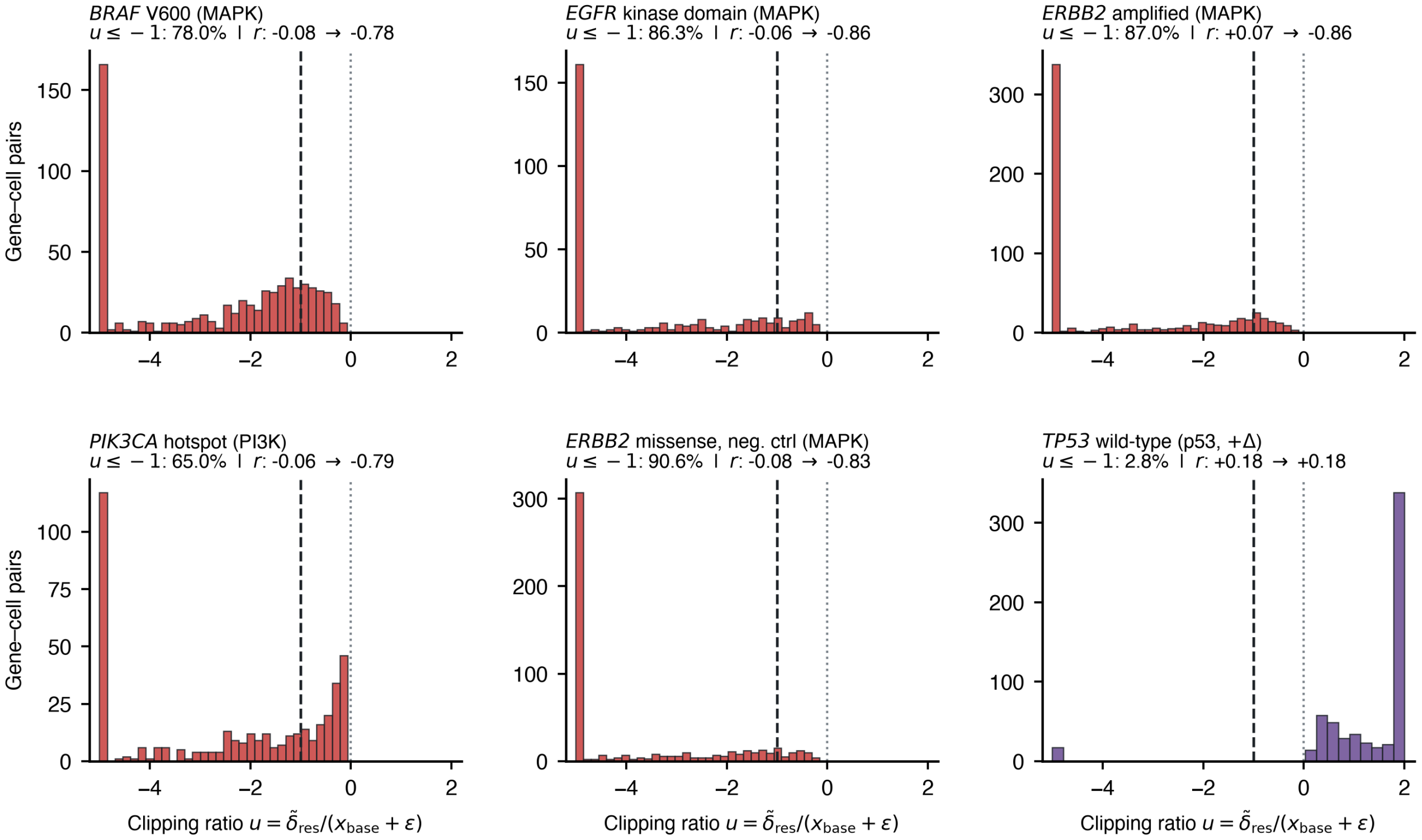

**Extended Data Fig. 4 | Distribution of the Equation M.9 clipping argument $u = x / (x_{\text{base}} + \varepsilon)$ across all six PRISM contrasts.** Negative-shift pathway entries sit predominantly in the hard-clipping regime ($u \leq$ -1.0; 65.0–90.6%), whereas positive-shift +Δ p53 remains unclipped.

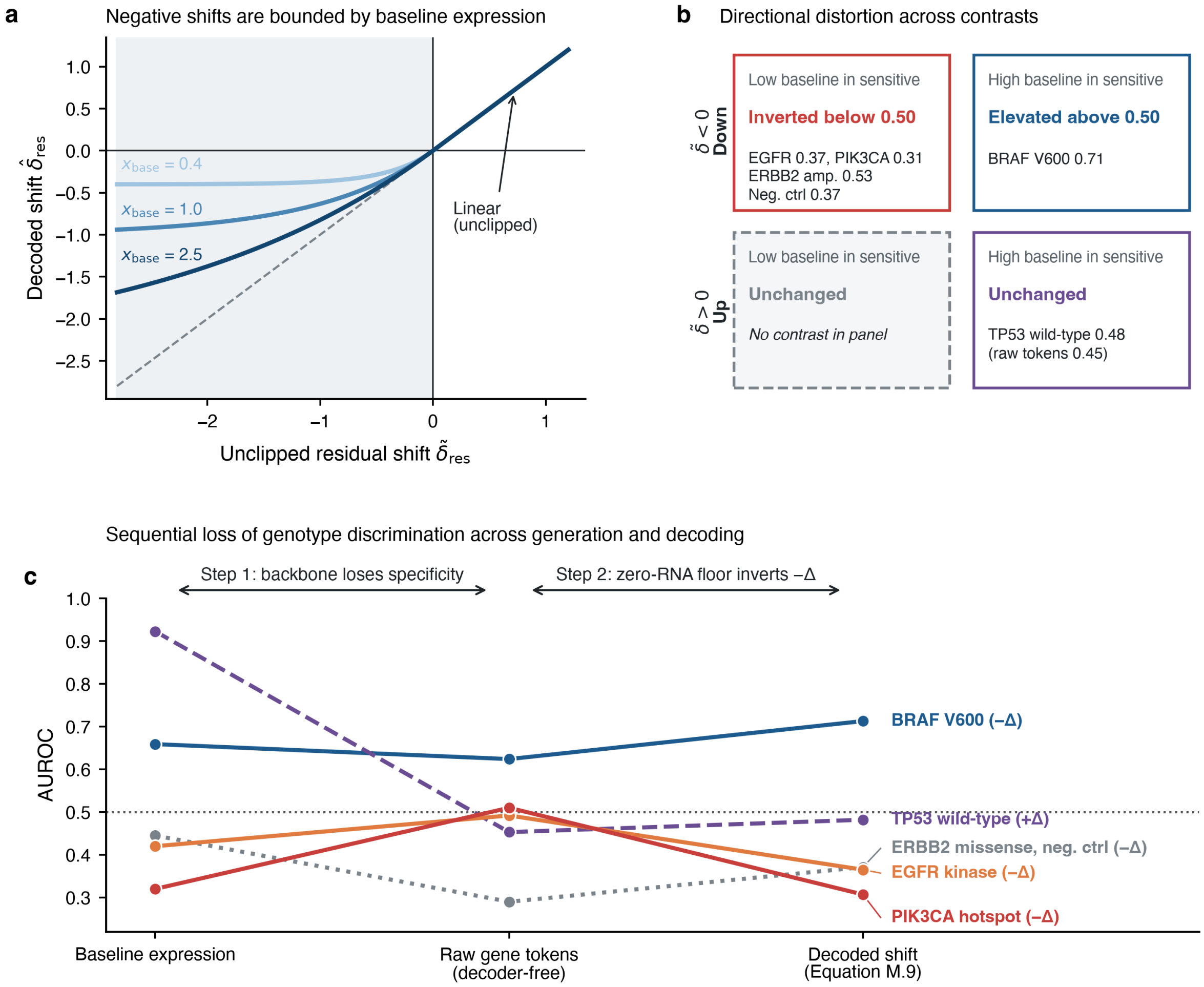

**d** Five empirical tests isolating Equation M.9 clipping

| Diagnostic test | Prediction under zero-RNA floor | Falsification criterion |
| --- | --- | --- |
| 1. Paired −G vs. +G split within each cell (6 contrasts) | Strong negative r (−0.84 to −0.75) for −G; near-zero (+0.04 to +0.23) for +G | No directional asymmetry between downregulated and upregulated genes |
| 2. Analytic inversion of Equation M.9 per gene | Inverted AUROCs realign toward decoder-free raw token scores | Sub-chance inversions persist after exact analytic inversion |
| 3. Pre-clip vs. post-clip baseline correlation | Unclipped outputs uncorrelated with baseline; post-clip shifts drop −0.70 to −0.92 | Correlation already present in unclipped MLP outputs |
| 4. Multiple +Δ programs (p53, UPR, apoptosis) | All positive-shift programs remain unclipped ($\Delta r = 0.00$) | Positive-shift programs also show baseline-dependent clipping |
| 5. Library-depth scaling (clipping ratio u) | Negative shifts cluster at $u \leq -1$ (65–91% hard clipping) | Negative shifts remain in linear regime ($\lvert u \rvert < 0.2$) |

**Extended Data Fig. 5 | Schematic of the Equation M.9 zero-RNA floor mechanism and five diagnostic tests.** Illustrates why a physically valid zero-expression floor leaves selective models unaffected while converting non-selective generic −Δ predictions into baseline-confounded rankings.

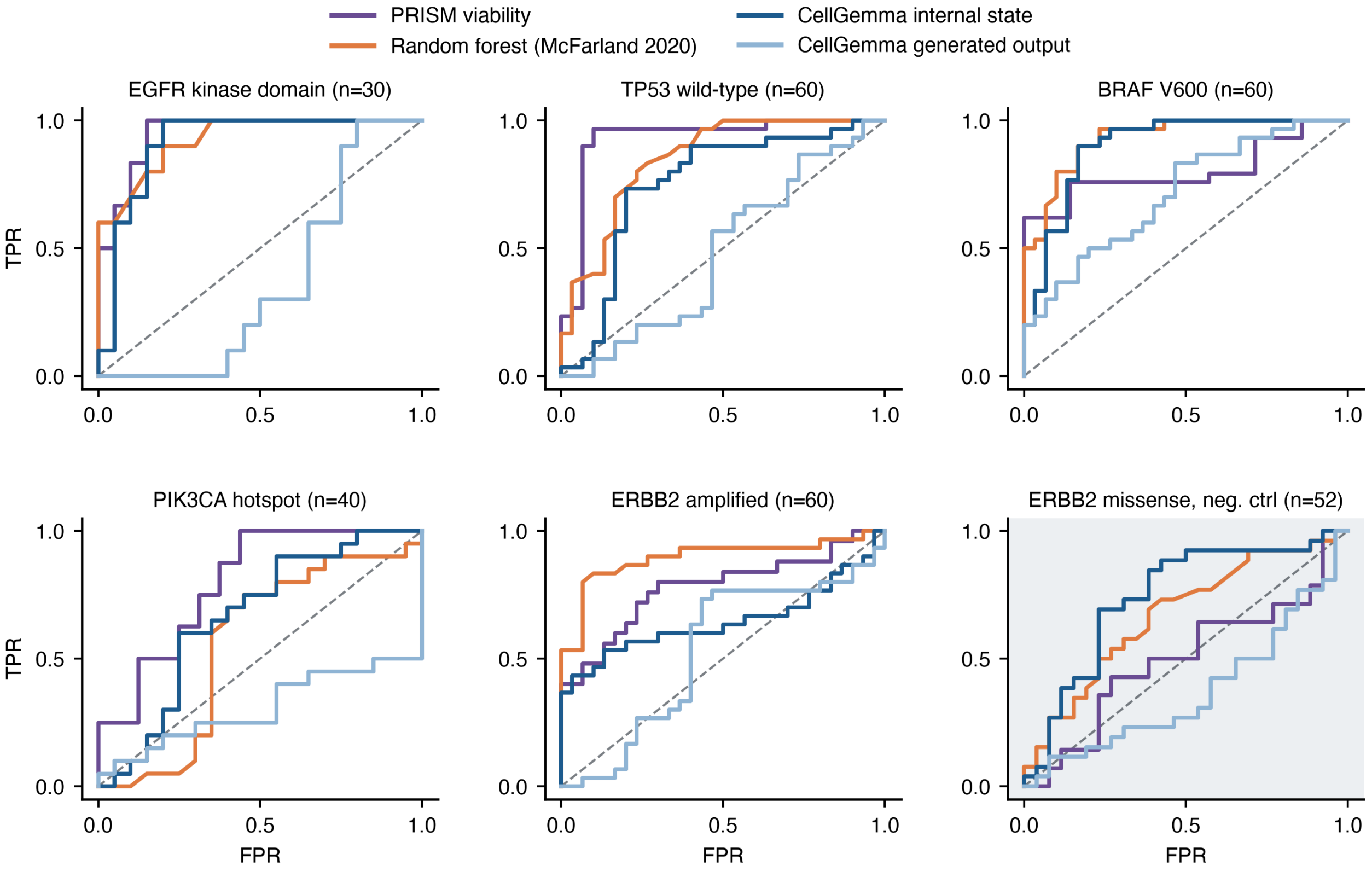

**Extended Data Fig. 6 | Complete PRISM ROC curves across all six genotype–drug contrasts.** True positive rate (TPR) versus false positive rate (FPR) curves underlying Fig. 1c (*ERBB2* missense negative control shaded).

# Extended Data Tables

**Extended Data Table 1 |** Within-model falsification ablations (Fig. 2) and causal mechanism proofs (Fig. 3).

| Audit | Test | Key Outcome | Conclusion |
| --- | --- | --- | --- |
| Ablation 1 | Decoder swap (Fig. 2a) | SciPlex 3 unfiltered near zero (+0.003 to +0.118) vs. internal state (+0.26 to +0.48) | Not decoder artefact |
| Ablation 2 | Prior removal (Fig. 2b) | All 5/5 ΔAUROC 95% CIs cross 0 ($p = 0.16–0.67$) | Not global-prior artefact |
| Ablation 3 | 2×2 *BRAF* labels (Fig. 2c) | Skin ($p = 0.71$) & MIX-Seq ($p = 0.38$) null; 200-gene $r = -0.007$ | Not label shortcut |
| Mechanism 1 | Active-only QC (Fig. 3a) | 131× MAPK prior ramp; 50% QC: $r$ −42%, *TP53* −15%, *BRAF* +9% | Reproduces failure |
| Mechanism 2 | Shrinkage sweep (Fig. 3b) | Heavy Ridge peaks Pearson Δ (0.391 / 0.388), $r$ negative (−0.146 / −0.201) | Objective–specificity clash |
| Mechanism 3 | Eq. M.9 floor (Fig. 3c) | 65–91% −Δ clipped ($\Delta r$ −0.70 to −0.92) vs. +Δ 0.00 ($p = 3.71 \times 10^{-8}$) | Drives sub-chance inversions |

**Extended Data Table 2 |** Blind resistant-tumor drug repurposing via frozen penultimate Ridge probe, unperturbed baseline Ridge and CellGemma generation.

| Cohort & Drug (Class) | PRISM CV $r$ | CG Gen. Rank | CG Ridge ($z$ / $\Delta z$) | Base. Ridge ($z$ / $\Delta z$) | Outcome |
| --- | ---: | ---: | ---: | ---: | --- |
| H3122-LR: vorinostat (HDACi) | 0.129 | — | +1.47 / +0.90 | −1.39 / +0.25 | HDACi elevated |
| H3122-LR: panobinostat (HDACi) | 0.178 | #11 / 11 | +0.49 / +0.27 | −1.48 / +0.17 | Experimental rescue restored |
| H3122-LR: crizotinib (ALK/MET) | 0.195 | — | +1.76 / +1.24 | +0.00 / +0.04 | CG same-class FP (MET/EMT) |
| H3122-LR: cobimetinib (MEKi) | 0.520 | #1 / 11 | −1.03 / −0.26 | −0.26 / −0.24 | Generic MEK demoted |
| H3122-LR: trametinib (MEKi) | 0.511 | #4 / 11 | −1.15 / −0.13 | −0.90 / −0.14 | Generic MEK demoted |
| PC9-D19: navitoclax (BCL2/XL) | 0.189 | #3 / 10 | +1.32 / +2.08 | +1.41 / +0.09 | Top persister vulnerability |
| PC9-D19: dasatinib (SRC/ABL) | 0.361 | #9 / 10 | +1.22 / +0.92 | +2.46 / +0.80 | Bypass vulnerability |
| PC9-D19: panobinostat (HDACi) | 0.178 | #6 / 10 | +0.26 / +0.83 | +1.13 / +1.08 | HDACi rescue |
| PC9-D19: cobimetinib (MEKi) | 0.520 | #1 / 10 | −1.60 / −0.86 | −0.70 / −0.31 | Generic MEK demoted |
| PC9-D19: trametinib (MEKi) | 0.511 | #2 / 10 | −1.68 / −1.25 | −0.37 / −0.43 | Generic MEK demoted |